\pdfoutput=1

\documentclass[sigconf]{acmart}

\usepackage{amssymb}
\usepackage{amsmath, amsfonts}

\usepackage{textcomp}
\usepackage{xcolor}
\usepackage{verbatim}
\usepackage{tablefootnote}

\usepackage{amsthm}    
\usepackage{geometry}  

\usepackage[libertine]{newtxmath}  

\usepackage{graphicx}
\usepackage{float}
\usepackage{dblfloatfix}
\usepackage{algpseudocode}
\usepackage[linesnumbered,ruled,vlined]{algorithm2e}
\usepackage{multirow}
\usepackage{booktabs}
\usepackage{bm}
\usepackage{tikz}
\newcommand{\circled}[1]{\tikz[baseline=(char.base)]{
  \node[shape=circle,draw,inner sep=1pt,minimum size=1em] (char) {#1};}}

\SetKwFor{ForEach}{ForEach}{do}{end}

\AtBeginDocument{%
  }

   \copyrightyear{2027}
\acmYear{2027}
\setcopyright{cc}
\setcctype{by}
\acmConference[SAC '27]{The 42nd ACM/SIGAPP Symposium on Applied Computing}{April 05--09, 2027}{Gwangju, Republic of Korea}
\acmBooktitle{The 42nd ACM/SIGAPP Symposium on Applied Computing (SAC '27), April 05--09, 2027, Gwangju, Republic of Korea}
\acmDOI{10.1145/3863959.3873422}
\acmISBN{979-8-4007-3136-5/2027/04}

\begin{document}




\title[ProSwiftSNNI: Memory-Aware Scheduling for Distributed Secure Neural Network Inference]{ProSwiftSNNI: Memory-Aware Scheduling for Distributed\\ Secure Neural Network Inference under Network Constraints}

\author{Kanwal Batool}
\email{k.batool@uva.nl}
\affiliation{%
\institution{University of Amsterdam}  
\city{Amsterdam}
  \country{Netherlands}}

  \author{Saleem Anwar}
\email{s.anwar@hr.nl}
\affiliation{%
\institution{Rotterdam University of Applied Sciences (RUAS)}  
\city{Rotterdam}
  \country{Netherlands}}

\author{Francesco Regazzoni}
\email{f.regazzoni@uva.nl}
\affiliation{%
\institution{University of Amsterdam }
\institution{USI Universit{\'a} della Svizzera italiana}
\city{Amsterdam}
  \country{Netherlands}}

    
\author{Andy Pimentel }
\email{a.d.pimentel@uva.nl}
\affiliation{%
\institution{University of Amsterdam}  
\city{Amsterdam}
  \country{Netherlands}}

\author{Zolt{\'a}n {\'A}d{\'a}m Mann}
\affiliation{%
\institution{University of M{\"u}nster}  
\city{M{\"u}nster}
  \country{Germany}}


\begin{abstract}
Secure Neural Network Inference (SNNI) allows a Client and a Server to run a neural network on the Client's private input without revealing the Client's private input to the Server or the model weights to the Client. Function Secret Sharing (FSS)-based SNNI frameworks use single-use cryptographic assets that a trusted Dealer generates during an \emph{offline preprocessing phase}. Each request consumes one cryptographic asset during the \emph{online inference phase}. In distributed SNNI, the Dealer and the Server run on separate nodes. Each request therefore requires \emph{cross-node
staging}. The Dealer generates a cryptographic asset and delivers the corresponding cryptographic keys to the Server and the Client. Generating cryptographic assets ahead of demand reduces staging delays but requires sufficient storage capacity. Existing schedulers, such as \emph{SwiftSNNI}, assume that the Dealer and the Server are co-located on a single machine. They do not account for \emph{cross-node delivery time} and \emph{storage} constraints.

We present \emph{ProSwiftSNNI}, the \emph{first memory-aware scheduler} for concurrent SNNI in distributed settings that treats \emph{cross-node staging} of cryptographic assets as a serving-scheduling problem. It runs the underlying SNNI protocol without modification. \emph{ProSwiftSNNI} serves requests using a reserve of pre-generated cryptographic assets to avoid on-demand generation on \emph{reserve-hits}. It also coordinates cryptographic asset generation, its cross-node delivery, and \emph{online inference phase} under storage and memory constraints.

We evaluate \emph{ProSwiftSNNI} on a multi-node testbed across LAN, WiFi, 5G, and WAN. Compared with the \emph{MS-SHARK} baseline, \emph{ProSwiftSNNI} reduces average turnaround time by up to $10.5\times$ and increases throughput by up to $2.6\times$. It achieves a \emph{reserve-hit} rate of $45$--$67\%$ and reduces peak memory usage by up to $28.5\%$.

\end{abstract}


\maketitle

\section{\label{sec:introduction}Introduction}

\begin{figure}[!b]
  \centering
  
  \includegraphics[width=\columnwidth]{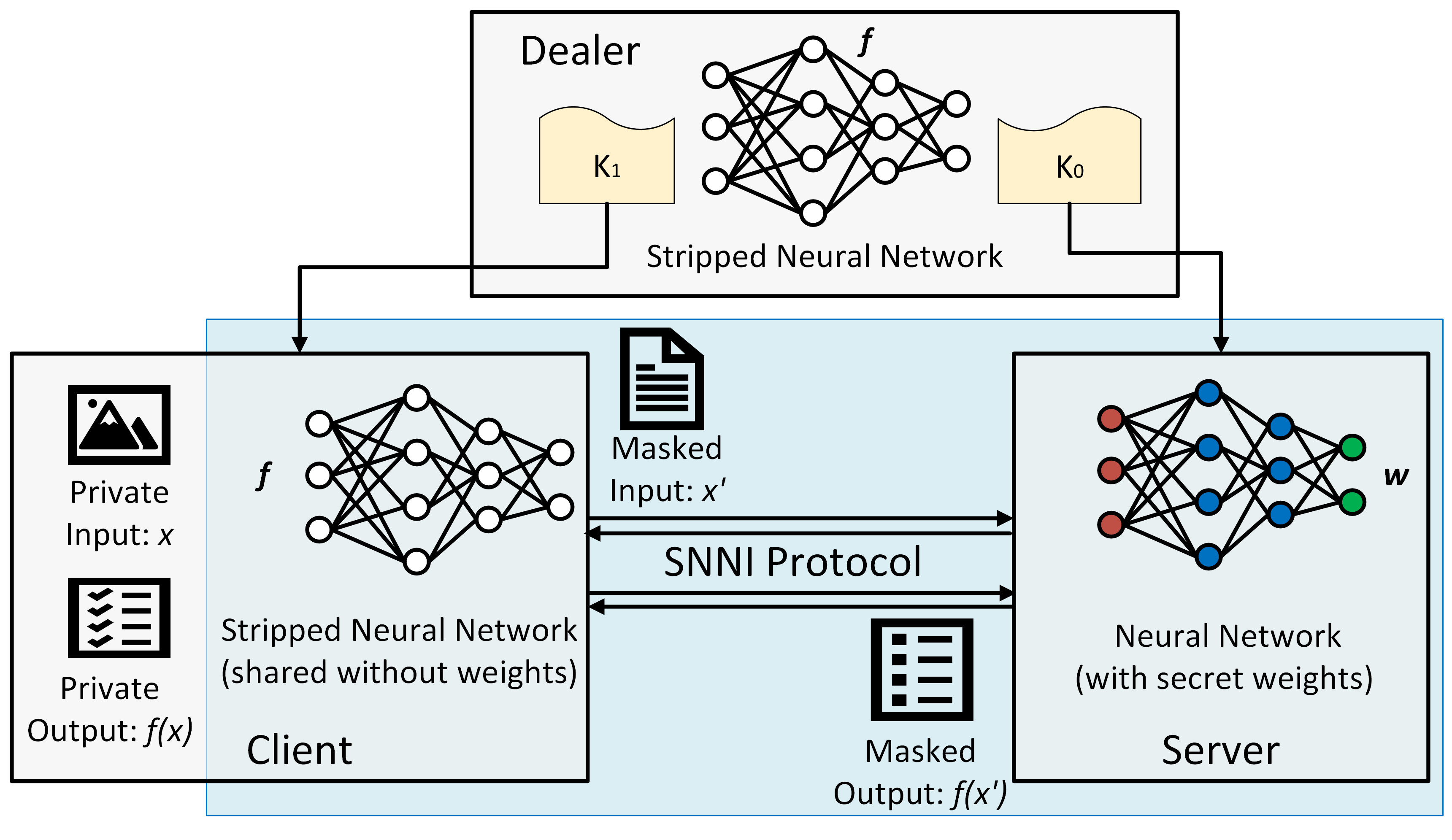}

  \caption{SNNI workflow under the trusted Dealer setting.}
  \Description{}
  \label{fig:SNNI_diagram}
\end{figure}

Machine Learning-as-a-Service (MLaaS) enables service providers to offer inference with pre-trained neural networks to remote Clients~\cite{mann2023towards}. Inference on sensitive data requires privacy for both the Client's input and the server's model weights~\cite{mann2023towards}. Secure Neural Network Inference (SNNI) provides these guarantees (see Figure~\ref{fig:SNNI_diagram}). The Client holds a private input $x$, the Server hosts a neural network $f$ with a public architecture and secret weights $w$. The Client learns only $f(x)$, the Server learns nothing about $x$ or $f(x)$.

Many efficient SNNI protocols use two phases~\cite{mishra2020delphi, jawalkar2024orca, gupta2025shark}. During the \emph{offline preprocessing phase} ($T_{pre}$), input-independent cryptographic assets are prepared before the Client's input arrives. In trusted-dealer SNNI protocols~\cite{ryffel2020ariann, jawalkar2024orca, gupta2023sigma, gupta2025shark}, a Dealer generates these cryptographic assets using only the neural network's architecture, without its weights (the \emph{stripped} neural network). Depending on the SNNI protocol, these cryptographic assets include Beaver triples~\cite{beaver1992efficient} and function secret sharing (FSS) keys~\cite{boyle2019secure, boyle2021function}. In FSS-based SNNI, each cryptographic asset consists of two keys with correlated randomness: $K_0$ for the Server and $K_1$ for the Client. During the \emph{online inference phase} ($T_{on}$), the Client and the Server use these keys to jointly evaluate $f$ on the Client's masked input $x'$. Only the Client learns $f(x)$. Under the trusted-dealer model~\cite{boyle2015function, boyle2019secure}, the Dealer neither colludes with either party nor learns anything about $x$, $w$, or $f(x)$. Since $K_1$ contains the Client's input masks, the Server must never access $K_1$ to preserve Client privacy.

In distributed SNNI, the Dealer and Server run on different nodes. This separation supports the non-collusion assumption and allows one Dealer to serve multiple Servers. It also prevents $T_{pre}$ from competing with $T_{on}$ for the Server's cores and memory.

The two-phase design creates a serving challenge in distributed SNNI deployments. Each request requires \emph{cross-node staging}: before $T_{on}$ begins, the Dealer generates a cryptographic asset and delivers $K_0$ to the Server and $K_1$ to the Client. These cryptographic assets can be large. Under the \emph{SHARK} SNNI protocol~\cite{gupta2025shark}, one VGG-16 inference consumes $33.8\,GiB$ of cryptographic keys. If staging starts only when a request arrives, this cost lies on the critical serving path of every request.

Prior SNNI work follows two directions, and neither addresses distributed serving. \emph{Protocol-level} systems reduce the cryptographic cost of each inference. They assume that cryptographic assets are available where they are consumed~\cite{storrier2023grotto, gupta2023sigma, fusefss2026}. \emph{Serving-level} systems schedule the two phases. \emph{SwiftSNNI}~\cite{swiftsnni} overlaps future $T_{pre}$ generation with active $T_{on}$ execution to improve resource utilization. However, it runs both phases on one Server. This deployment conflicts with the non-collusion assumption. To our knowledge, no existing SNNI scheduler coordinates cross-node delivery and accounts for the storage required to stage large cryptographic assets.

A natural way to hide staging cost is to generate cryptographic assets ahead of demand. This creates a \emph{reserve} between $T_{pre}$ and $T_{on}$. Requests that find a cryptographic asset in the reserve avoid $T_{pre}$ generation on the critical serving path. However, a reserve introduces three challenges. \circled{C1}~\emph{Reserve depletion.} Sustained demand can drain the reserve faster than the Dealer can replenish it. $T_{pre}$ generation then returns to the critical serving path~\cite{GarimellaPI} (Section~\ref{sec:evaluation}; EQ1). \circled{C2}~\emph{Storage and memory limits.} Each cryptographic asset occupies Dealer storage. Storing preprocessed material per inference is itself costly~\cite{garimella2021cryptonite}. Cryptographic assets for large models may exceed the storage budget. $T_{pre}$ generation and $T_{on}$ inference also require memory, and running out of memory causes paging (Section~\ref{sec:evaluation}; EQ2). \circled{C3}~\emph{Cross-node delivery cost.} The Client's key, $K_1$, must cross the network after the Client announces a request. A reserve cannot hide this cross-node delivery. As bandwidth decreases, cross-node delivery becomes the dominant staging cost (Section~\ref{sec:evaluation}; EQ3).

We present \emph{ProSwiftSNNI}\footnote{\emph{ProSwiftSNNI} is open source: \url{https://github.com/KanwalBat00l/ProSwiftSNNI}.}, the \emph{first memory-aware scheduler} for concurrent distributed SNNI. To our knowledge, it is the first scheduler to treat cross-node staging of cryptographic assets as a serving-scheduling problem. It runs the underlying SNNI protocol without modification. \emph{ProSwiftSNNI} serves requests from a reserve of pre-generated cryptographic assets. A background replenisher refills each model's reserve toward a target. On-demand $T_{pre}$ generation for requests that miss the reserve takes priority over replenishment (C1). The reserve targets satisfy the storage budget. The Dealer starts each $T_{pre}$ job only when sufficient memory is available (C2). The Dispatcher starts each $T_{on}$ job only when both keys are staged and the required cores are free. Advance notices of planned requests trigger $T_{pre}$ generation and cross-node delivery before the Client's input arrives. Size-classed delivery lanes prevent small keys from waiting behind large ones (C3). The Dispatcher orders $T_{on}$ jobs by either First Come First Served (FCFS) or Shortest Job First with aging (SJF+aging).

We evaluate \emph{ProSwiftSNNI} with separate Dealer, Server, and Client nodes. We use five models, ranging from a small MNIST classifier~\cite{zhu2018classification} to VGG-16~\cite{simonyan2014very} on ImageNet~\cite{deng2009imagenet, krizhevsky2012imagenet, russakovsky2015imagenet}. We evaluate two workloads and four Client network tiers: LAN, WiFi, 5G, and WAN. Our baseline is \emph{MS-SHARK}, the reference deployment of \emph{SHARK} on the same nodes. It generates each cryptographic asset when a request arrives, maintains no reserve, and processes requests sequentially. Our contributions are as follows:

\begin{itemize}
\item We identify \emph{cross-node staging} as a bottleneck in distributed SNNI. We formulate SNNI serving as a Resource-Constrained Multi-Project Scheduling Problem (RCMPSP). Each single-use cryptographic asset acts as a cumulative resource. The $T_{pre}$ job generates the cryptographic asset, and the $T_{on}$ job consumes it. Storage limits the number of cryptographic assets that the reserve can hold (Section~\ref{sec:ProblemFormulation}).

\item We design and implement \emph{ProSwiftSNNI} using \emph{SHARK}, an FSS-based two-party SNNI protocol for the distributed trusted-dealer setting. We do so without modifying the SNNI protocol. The reserve, memory-aware $T_{pre}$ generation, and advance-notice delivery address challenges C1--C3 (Section~\ref{sec:SwiftSNNIX}).

\item We evaluate \emph{ProSwiftSNNI} against \emph{MS-SHARK}. It reduces average turnaround time by up to $10.5\times$ (with a \(4.9\times\) geometric mean)  and increases throughput by up to $2.6\times$ (with a \(2.1\times\) geometric mean. It achieves reserve-hit rates of $45$--$67\%$ and reduces combined peak memory usage by up to $28.5\%$ (Section~\ref{sec:evaluation}).

\end{itemize}

The rest of the paper is organized as follows. Section~\ref{sec:ProblemFormulation} presents the system model and formulates SNNI serving as an RCMPSP. Section~\ref{sec:SwiftSNNIX} describes the design of \emph{ProSwiftSNNI}. Section~\ref{sec:methodology} presents the experimental methodology. Section~\ref{sec:evaluation} describes the evaluation. Section~\ref{sec:relatedwork} discusses related work. Section~\ref{sec:conclusion} concludes the paper.

\section{\label{sec:ProblemFormulation}System Model}

We consider a secure MLaaS deployment with multiple nodes.
The \textbf{Dealer} ($D$) runs the \emph{offline
preprocessing phase}. It generates cryptographic assets
using $P_D$ cores and $M_D$ memory. It stores reserved cryptographic assets within a storage budget of $M_D^{{res}}$. The \textbf{Server} ($S$) runs the \emph{online inference phase} using $P_S$ cores and $M_S$ memory. It stores a set of model variants $\mathcal{N}=\{n_1,\ldots,n_{|\mathcal{N}|}\}$. Each variant $n$ represents a model at a given batch size. A \textbf{Client} $\mathit{cl}\in\mathcal{C}=\{\mathit{cl}_1,\ldots,\mathit{cl}_{|\mathcal{C}|}\}$ announces each request in advance. It submits a secret-shared input and receives the inference result \cite{de2023secure}. 

This setting follows the preprocessing model of FSS-based SNNI~\cite{boyle2019secure, boyle2021function}. A cryptographic asset for model variant $n$ consists of two keys: the Server key $K_0$ (\emph{server.dat}) and the Client key $K_1$ (\emph{client.dat}). Their sizes are $\sigma_S(n)$ and $\sigma_C(n)$, respectively. The total size of cryptographic asset is $\sigma(n)=\sigma_S(n)+\sigma_C(n)$.

The Dealer delivers $K_0$ to a staging store on $S$. It uses either storage shared only by $D$ and $S$ or over the network. The Dealer delivers $K_1$ to the Client over the network. A cryptographic asset is \emph{staged} when $K_0$ is in the staging store and $K_1$ reached the Client. Since cryptographic assets are input-independent, the Dealer can generate them in advance. Cryptographic assets are \emph{single-use}: reusing a cryptographic asset across two $T_{on}$ jobs would break security.

\emph{ProSwiftSNNI} does not modify the underlying SNNI protocol. It inherits the SNNI protocol's security guarantees. The Dealer is trusted to perform \emph{offline preprocessing} and does not collude with the Server. We instantiate the SNNI protocol with SHARK~\cite{gupta2025shark}, which provides security against a malicious Server or Client. In both delivery modes, $K_1$ remains in a Dealer-only directory. The Server cannot access this directory. The advance notice reveals the requested model and its timing to the Dealer. It does not reveal the private input or model weights. Timing side channels of the SNNI protocol are outside our scope.

Client $\mathit{cl}_j$ announces request $j$ through an advance notice $a_j=(n_j,B_j)$ at time $t_{a,j}$. Here, $B_j$ is the batch size of model variant $n_j$. Its secret-shared input arrives at time $t_{in,j}\ge t_{a,j}$. We define the
\emph{lead time} as $L_j=t_{in,j}-t_{a,j}$. Setting $L_j=0$ represents a system without advance notice.

Each request maps to a pair of jobs, $(T_{pre,j},T_{on,j})$. The \emph{offline preprocessing} ($T_{pre,j}$) job generates one cryptographic asset. It takes $e_{pre}(n_j)$ time on $c_{pre}(n_j)$ Dealer cores and uses $m_{pre}(n_j)$ of Dealer memory.

The \emph{online inference} ($T_{on,j}$) job consumes this cryptographic asset. It takes $e_{on}(n_j)$ profiled execution time on $c_{on}(n_j)$ Server cores and uses $m_{on}(n_j)$ of Server memory. It runs from $t_{start,j}$ to $t_{fin,j}$. Let $\mathcal{J}$ denote the set of requests in a workload.


Let $I(n)$ denote the number of unused cryptographic assets for model variant $n$ in the Dealer's reserve. Let $Q^\star(n)$ denote the target reserve size, which corresponds to the order-up-to level of an inventory policy~\cite{arrow1951optimal}. Request $j$ is a \emph{reserve-hit} ($h_j=0$) if $I(n_j)>0$ at $t_{a,j}$. Otherwise, it is a \emph{reserve-miss} ($h_j=1$).
 
The cryptographic asset for request $j$ is fully staged at time:
\[
t^{{ready}}_j = t_{a,j}
+ \underbrace{h_j\bigl(W_{gen,j}+e_{pre}(n_j)\bigr)}_{\text{generation}}
+ \underbrace{W_{dist,j}+\tau_j}_{\text{delivery}},
\]
where $W_{gen,j}$ is the wait before $T_{pre}$ generation, including the wait for Dealer memory, and $W_{dist,j}$ is the wait in the \emph{Distribution Queue} before cross-node delivery. With a shared staging storage,
$K_0$ is available when $T_{pre}$ generation ends. Thus, cross-node delivery of
$K_1$ completes staging. The cross-node delivery time
$\tau_j$ is the smallest $\tau$ that satisfies:
\[
\int_{t^{tx}_j}^{t^{tx}_j+\tau} BW_j(t)\,dt=\sigma_C(n_j),
\]
where $t^{tx}_j$ is the cross-node delivery start time and $BW_j(t)$
is the allocated bandwidth. The staging delay on the
critical serving path is:
\[
d_j=\max\bigl(0,\,t^{{ready}}_j-t_{{in},j}\bigr).
\]
This delay is zero when the lead time covers the staging time, i.e., when $L_j\ge t^{{ready}}_j-t_{a,j}$.

We model distributed SNNI serving as a
Resource-Constrained Multi-Project Scheduling Problem
(RCMPSP)~\cite{sanchez2023resource,artigues2025fifty}.
Cores and network bandwidth are \emph{renewable}
resources. Cryptographic assets are a \emph{cumulative}
inventory resource~\cite{neumann2003project}. Each
$T_{pre}$ job adds one cryptographic asset, and each $T_{on}$ job
consumes one. The Dealer's storage budget limits this
inventory. To our knowledge, this is the first
formulation of SNNI serving to model cryptographic asset inventory, cross-node staging, and
memory footprint as scheduling constraints. RCMPSP is
NP-hard~\cite{blazewicz1983scheduling,artigues2025fifty}. Therefore, \emph{ProSwiftSNNI} uses list-scheduling heuristics~\cite{graham1966bounds}(Section~\ref{subsec:algo}).

\begin{figure*}[tb]
  \begin{center}
  \includegraphics[width=\textwidth]{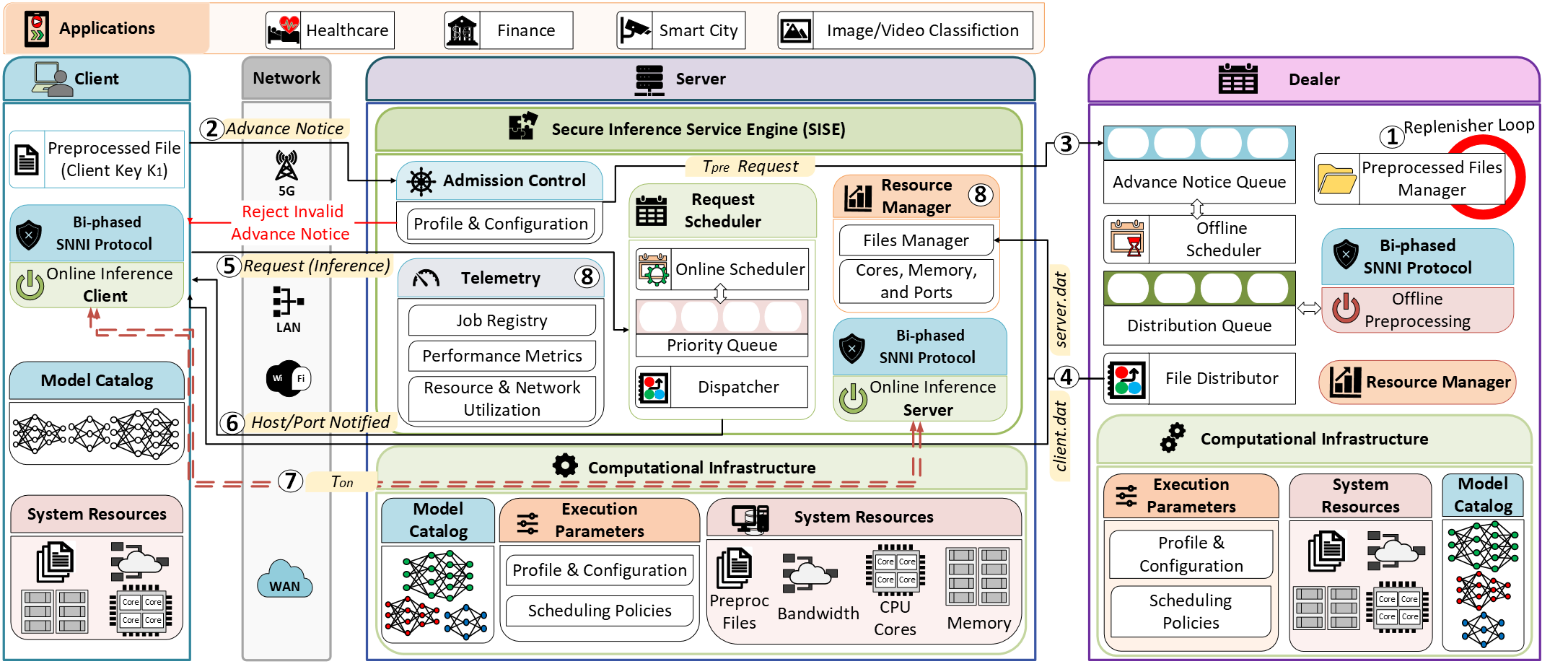}
  \caption{\emph{ProSwiftSNNI} architecture and execution flow for one request. Circled numbers indicate the steps described in Section~\ref{subsec:ExecutionFlow}. The files \emph{server.dat} and \emph{client.dat} contain the Server key $K_0$ and the Client key $K_1$, respectively. Dashed red lines indicate the online inference phase ($T_{{on}}$) between the Client and the Server.}
  \label{fig:SNNIarch_diagram}
  \end{center}
\end{figure*}

Let $\mathcal{A}_t$ and $\mathcal{G}_t$ denote the sets of
$T_{on}$ jobs active on $S$ and the $T_{pre}$ jobs
active on $D$ at time $t$, respectively. A valid schedule must satisfy the following constraints:
\begin{itemize}
    \item \emph{Precedence:} The $T_{on}$ job starts only after the client input arrives and the cryptographic asset is staged:
    \[
    t_{start,j}\ge
    \max\bigl(t_{in,j},\,t^{ready}_j\bigr).
    \]

    \item \emph{Non-preemption:} $T_{on,j}$ job holds its $c(n_j)$ cores from $t_{start,j}$ to $t_{fin,j}$.

    \item \emph{Cores:} The Server and the Dealer use at most $P_S$ and $P_D$ cores, respectively:
   \[
\sum_{j\in\mathcal{A}_t}c(n_j)\le P_S,
\qquad
\sum_{j\in\mathcal{G}_t}c_{pre}(n_j)\le P_D.
\]
    \item \emph{Bandwidth:} The total allocated bandwidth does not exceed the available network capacity $BW_{\max}$:
    \[
    \sum_j BW_j(t)\le BW_{\max}.
    \]

    \item \emph{Dealer memory:} The memory used by active $T_{pre}$ jobs does not exceed $M_D$:
    \[
    u_D(t)=\sum_{j\in\mathcal{G}_t}m_{pre}(n_j)\le M_D.
    \]

    \item \emph{Reserve storage:} The reserve targets fit within the storage budget:
    \[
    \sum_n Q^\star(n)\,\sigma(n)\le M_D^{res}.
    \]
\end{itemize}

Exceeding $M_D$ causes paging and reduces throughput
\cite{gu2017efficient}. Dealer memory is therefore a
hard constraint. 

We measure the turnaround time of request $j$ from its advance notice:
\[
\mathit{TAT}_j=t_{fin,j}-t_{a,j}.
\]

The wait of request $j$ includes three components: the lead time, the staging delay, and the wait for $c(n_j)$ Server cores. It is given by $W_j=L_j+d_j+W_{sched,j}$. We define $W_{sched,j}$ as follows:
\[
W_{sched,j}
=t_{start,j}
-\max\bigl(t_{in,j},t^{ready}_j\bigr).
\]

Using these definitions, we obtain:
\[
\mathit{TAT}_j =
L_j+d_j+W_{sched,j}
+\bigl(t_{fin,j}-t_{start,j}\bigr),
\]

For \emph{ProSwiftSNNI}, the service time is the time required to complete the $T_{on}$ job. It can exceed $e_{on}(n_j)$, which we profile in isolation. This difference occurs because concurrent jobs share memory bandwidth, caches, and network resources.

The mean turnaround time is the average across all requests:
\[
\overline{\mathit{TAT}}=\frac{1}{|\mathcal{J}|}\sum_{j\in\mathcal{J}}\mathit{TAT}_j.
\]

The makespan is the time between the first advance notice and the last request completion:
\[
C_{\max}=\max_j t_{{fin},j}-\min_j t_{a,j}.
\]
The throughput is the number of completed requests per unit of makespan:
\[
X=\frac{|\mathcal{J}|}{C_{\max}}
\]

The \emph{reserve-hit} rate is the fraction of requests that find an available cryptographic asset at the time of their advance notice:
\[
H=\frac{\bigl|\{j\in\mathcal{J}:h_j=0\}\bigr|}{|\mathcal{J}|}.
\]

Let $u^{obs}_S(t)$ and $u^{obs}_D(t)$ denote the measured memory usage of $S$ and $D$, respectively. We define peak memory as follows:
\[
\mu_{peak}=\max_t u^{obs}_S(t)+\max_t u^{obs}_D(t).
\] 

A schedule $\phi$ determines the reserve targets $Q^\star$. It also determines the $T_{pre}$ generation and cross-node delivery order on $D$, and the $T_{on}$ dispatch order and core assignment on $S$. Let $\Phi$ denote the set of schedules that satisfy all constraints. The service provider solves the following bi-objective optimisation problem:
\[
\min_{\phi\in\Phi}\ \Bigl(\overline{\mathit{TAT}}(\phi),\,-X(\phi)\Bigr).
\]

A larger reserve increases $H$ and reduces more $T_{pre}$ generation time on the critical serving path. This can lower $\overline{\mathit{TAT}}$. However, a larger reserve also consumes Dealer storage and core time.
 
\section{\label{sec:SwiftSNNIX}\emph{ProSwiftSNNI}: System Design}
\emph{ProSwiftSNNI} distributes scheduling across the three nodes
described in Section~\ref{sec:ProblemFormulation}. This section describes
the system architecture (Section~\ref{SystemArchitecture}), the technical execution flow of a request (Section~\ref{subsec:ExecutionFlow}), and scheduling procedures (Section~\ref{subsec:algo}).

\subsection{\label{SystemArchitecture}System Architecture}
Figure~\ref{fig:SNNIarch_diagram} shows the three nodes,
their components, and the networks that connect them.

\noindent\textbf{Dealer.}
The \emph{Advance Notice Queue} receives $T_{pre}$ requests for admitted advance notices from the Server. The \emph{Offline Scheduler} processes these requests. The \emph{Preprocessed File Manager (PFM)} tracks the reserve
inventory $I(n)$ and the target $Q^\star(n)$ of each model. The \emph{Replenisher Loop} refills the reserve toward this target. \emph{Offline Preprocessing} generates each cryptographic asset using the unmodified \emph{offline preprocessing phase} of the \emph{Bi-phased SNNI Protocol} (SHARK~\cite{gupta2025shark} in our
implementation). 

The \emph{Distribution Queue} holds completed cryptographic assets
that await cross-node delivery. Its size-classed lanes schedule transfers using shortest-job-first (SJF)~\cite{harcholbalter2003size}. This prevents small keys from waiting behind large ones. The \emph{File
Distributor} delivers the Server key $K_0$
(\emph{server.dat}) to the Server. It streams the Client key
$K_1$ (\emph{client.dat}) to the Client from a Dealer-only directory. The
\emph{Resource Manager} tracks core, memory, storage,
and bandwidth usage. It allocates these resources to $T_{pre}$ generation and distribution tasks.

\noindent\textbf{Server.}
The \emph{Secure Inference Service Engine} (SISE) runs
on the Server. \emph{Admission Control} validates
advance notices against the \emph{Model Catalog}.  The \emph{Model Catalog} stores the profiled online execution time ($e_{on}(n)$) and core count ($c(n)$) of each model. \emph{Telemetry} maintains the \emph{Job Registry} and records performance
metrics as well as resource and network utilization.

The \emph{Request Scheduler} maintains the
\emph{Priority Queue} ($Q_{PQ}$) of jobs whose inputs have
arrived. Its \emph{Online Scheduler} orders these $T_{on}$ jobs by FCFS or SJF+aging. Its \emph{Dispatcher} starts a $T_{on}$ job only when both keys are staged and the required cores are free. The \emph{Resource Manager} pins $T_{on}$ jobs
to their cores, assigns ports, and tracks memory usage. Its \emph{Files Manager} stores $K_0$ until the $T_{on}$ job completes.
The \emph{Online Inference Server} runs the unmodified
\emph{online inference phase} of the \emph{Bi-phased SNNI Protocol}
with the Client.

\noindent\textbf{Client.}
The Client sends advance notices to the Server and
receives $K_1$ (\emph{client.dat}) from the Dealer. It submits its secret-shared input to
the Server. Its \emph{Online Inference Client} runs the \emph{online inference phase} with the Server. The Client
learns only its own result. It does not learn the scheduler state at the Dealer or the Server.

All three nodes maintain a \emph{Model Catalog} and \emph{System Resources}. The \emph{Server} and the
\emph{Dealer} also maintain \emph{Execution Parameters}, which include profiles, configuration, and scheduling policies.

\subsection{\label{subsec:ExecutionFlow}Technical Execution Flow}
Figure~\ref{fig:SNNIarch_diagram} illustrates the technical execution flow of one request.

{\large \textcircled{\small 1}}~
Before requests arrive, the \emph{Replenisher Loop}
(\textsc{Replenish}) uses idle Dealer cores to fill each
model's reserve up to $Q^\star(n)$. It generates cryptographic assets
only when $I(n)<Q^\star(n)$ and the reserve fits within
the storage budget $M_D^{{res}}$. This keeps cryptographic assets available for future advance notices. Before each $T_{pre}$ generation,
including on-demand generation in step~{\small\textcircled{\tiny 3}}, the \emph{Resource Manager} checks whether sufficient Dealer
memory is available. Generation proceeds only when
$u_D + m_{pre}(n) \le M_D$. {\large \textcircled{\small 2}}~
The Client sends an advance notice $a_j$ with the model 
$n_j$ and batch size $B_j$. \emph{Admission Control}
(\textsc{Admit}) rejects invalid advance notices. For each valid advance notice, it records the arrival time $t_{a,j}$ and registers a job pair in the \emph{Job Registry}: a $T_{pre}$ job on the Dealer and a $T_{on}$ job on the
Server. {\large \textcircled{\small 3}}~
\emph{Admission Control} sends a $T_{pre}$ job request to the \emph{Advance Notice Queue} (\textsc{Assign}). On a \emph{reserve-hit}, the \emph{Offline Scheduler} claims a reserved cryptographic asset and decrements $I(n)$. This claim triggers the \emph{Replenisher Loop}. On a \emph{reserve-miss}, the \emph{Offline Scheduler} places an on-demand $T_{pre}$ job ahead of background replenishment. \emph{Offline Preprocessing} then generates the cryptographic asset (\textsc{Gen}). {\large \textcircled{\small 4}}~
The \emph{File Distributor} delivers $K_0$ (\emph{server.dat}) to the Server's \emph{Files Manager} and $K_1$ (\emph{client.dat}) to the Client. It then reports the cryptographic asset's readiness to the \emph{Job
Registry} and releases its storage: $s_D \leftarrow s_D - \sigma(n)$. On a \emph{reserve-hit}, cross-node delivery starts at $t_{a,j}$ and overlaps with the request's lead time. {\large \textcircled{\small 5}}~The Client submits its secret-shared input. The \emph{Request Scheduler} adds the $T_{on}$ job to the priority queue ($Q_{PQ}$). Every job in $Q_{PQ}$ therefore already has its input. A job becomes eligible when its input has arrived, its cryptographic asset is staged ($\rho(j)$), and at least $c(n_j)$ cores are free. The \emph{Online Scheduler} (\textsc{Dispatch}) selects the next eligible $T_{on}$ job by FCFS or SJF+aging (Eq.~\eqref{eq:sjf}). The \emph{Dispatcher} assigns $c(n_j)$ free cores to the $T_{on}$ job. The \emph{Resource Manager} pins the $T_{on}$ job to these cores and assigns a port. {\large \textcircled{\small 6}}~The Server sends the host and port to the Client.{\large \textcircled{\small 7}}~The \emph{Online Inference Client} and the \emph{Online Inference Server} execute the $T_{on}$ job using the assigned cryptographic asset. {\large \textcircled{\small 8}}~When the $T_{on}$ job completes, the Client receives the result (\textsc{OnComplete}). The Server's \emph{Files Manager} deletes $K_0$, and the Client discards $K_1$. Deleting both keys enforces the single-use property of each cryptographic asset. The \emph{Resource Manager} then releases the cores and port. \emph{Telemetry} records the completed job.

\begin{table*}[tb]
\centering
\caption{Benchmark model specifications. Model batch size denotes the number of inputs per inference. The Client's key denotes the cryptographic asset half, and $c(n)$ denotes the profiled core count. $e_{pre}$ and $e_{on}$ denote the profiled execution times of a single request running in isolation over LAN. $e_{on}$ uses $c(n)$ cores. Workload counts are reported per model.}
\label{tab:model_specs}
\footnotesize
\setlength{\tabcolsep}{5pt}
\begin{tabular}{lccccccccccc}
\toprule
\multirow{2}{*}{\textbf{Model\_Batch size}} &
\multirow{2}{*}{\textbf{Dataset}} &
\multicolumn{2}{c}{\textbf{Linear}} &
\multicolumn{2}{c}{\textbf{Non-Linear}} &
\multicolumn{2}{c}{\textbf{Workload (200 requests each)}} &
\multirow{2}{*}{\textbf{\shortstack{Client Key\\(GiB)}}} &
\multicolumn{2}{c}{\textbf{Execution Times (s)}} &
\multirow{2}{*}{\textbf{\shortstack{Cores\\($c(n)$)}}}\\
\cmidrule(lr){3-4} \cmidrule(lr){5-6} \cmidrule(lr){7-8} \cmidrule(lr){10-11}
& & \textbf{Conv} & \textbf{FC} & \textbf{ReLU} &
\textbf{MaxPool} & \textbf{Light-Dominant} & \textbf{Mixed} &
& $e_{pre}$ & $e_{on}$ & \\
\midrule

M1\_8~\cite{liu2017oblivious} & MNIST~\cite{zhu2018classification}    & 2 &1  & 2&2    & 132 & 80 & 0.15  & 0.91 & 1.18 & 2\\
M2\_1~\cite{liu2017oblivious} & CIFAR-10~\cite{doon2018cifar} & 4 & 1  & 4&2  & 22 & 40 & 0.40  & 2.23 & 1.4 & 4\\
HiNet\_4~\cite{DeepLearningTrainingMPC}   & CIFAR-10~\cite{doon2018cifar} & 2&1  & 2&1 & 30 & 40 & 0.90  &5.26 & 1.67 &4 \\
AlexNet\_1~\cite{krizhevsky2012imagenet} & ImageNet~\cite{deng2009imagenet} & 5&3  & 5&3 & 14  & 30 & 5.47  &15.58 & 9.17 &4 \\
VGG-16\_1~\cite{simonyan2014very}  & ImageNet~\cite{deng2009imagenet} & 13&3 & 13&5 & 2  & 10 & 33.8   & 165.26 & 9.1 &16\\
\bottomrule
\end{tabular}
\end{table*}

\begin{algorithm}[tb]
\caption{\emph{ProSwiftSNNI} scheduling. \textsc{Gen}, \textsc{Replenish} and \textsc{Assign} run on the Dealer; \textsc{Admit}, \textsc{OnInput}, \textsc{Dispatch} and \textsc{OnComplete} run on the Server.}
\label{alg:proswift}
\SetAlgoNlRelativeSize{-1}
\DontPrintSemicolon
\scriptsize
\SetKwInput{KwEvent}{Events}
\SetKwInput{KwParam}{Parameters}
\SetKwInput{KwState}{State}
\SetKwInput{KwNot}{Notation}
\SetKwProg{Proc}{Procedure}{:}{}
\SetKw{Continue}{continue}\SetKw{Await}{await}

\KwEvent{notice $a_j=(n_j,B_j)$ at $t_{a,j}$; input of $j$; asset-ready; completion of $T_{on,j}$}
\KwParam{cores $P_S$; Dealer memory $M_D$; storage budget $M_D^{{res}}$; targets $Q^\star(n)$; policy $\pi\in\{\textsc{fcfs},\textsc{sjf+aging}\}$; aging $\beta$; profiled $e_{on}(n)$, $c(n)$, $m_{pre}(n)$, $\sigma(n)$}
\KwState{Dealer: $I(n)$, $s_D$, $u_D$; Server: $Q_{PQ}$, free cores $F$ ($F_0=\{1,\ldots,P_S\}$)}
\KwNot{$\rho(j)\equiv(K_{0,j}\text{ at }S)\wedge(K_{1,j}\text{ at }C)$;\quad $\ell_j=e_{on}(n_j)$;\quad $\delta_j=t-t_{{in},j}$}
\BlankLine

\Proc{\textsc{Gen}$(n)$}{\tcp{memory gate}
  \Await $u_D+m_{pre}(n)\le M_D$\;
  $u_D\leftarrow u_D+m_{pre}(n)$;\quad \texttt{gen}$(n)$;\quad $u_D\leftarrow u_D-m_{pre}(n)$;\quad $s_D\leftarrow s_D+\sigma(n)$\;
}

\Proc{\textsc{Replenish}}{
  \While{serving}{
    \ForEach{$n:\ I(n)<Q^\star(n)\ \wedge\ s_D+\sigma(n)\le M_D^{{res}}$}{
      \textsc{Gen}$(n)$;\quad $I(n)\leftarrow I(n)+1$\;
    }
    \Await \texttt{claim}\;
  }
}

\Proc{\textsc{Assign}$(j)$}{\tcp{priority over \textsc{Replenish}}
  \uIf{$I(n_j)>0$}{$I(n_j)\leftarrow I(n_j)-1$;\quad \texttt{claim}$(j)$\tcp*{hit}}
  \Else{\textsc{Gen}$(n_j)$\tcp*{miss}}
  \texttt{stage}$(j)$: $K_{0,j}\to S$,\ $K_{1,j}\to C$\tcp*{size-classed SJF lanes}
  $s_D\leftarrow s_D-\sigma(n_j)$\tcp*{after both delivered}
}

\Proc{\textsc{Admit}$(a_j)$}{
  \lIf{$\neg\,\texttt{valid}(a_j)$}{\texttt{reject}$(a_j)$; \Return}
  \texttt{register}$(j)$;\quad \textsc{Assign}$(j)$ at $D$\;
}

\Proc{\textsc{OnInput}$(j)$}{
  $t_{{in},j}\leftarrow t$;\quad $Q_{PQ}\leftarrow Q_{PQ}\cup\{j\}$\;
}

\Proc{\textsc{Dispatch}}{
  \While{serving}{
    $R\leftarrow\{\,j\in Q_{PQ}:\ \rho(j)\wedge|F|\ge c(n_j)\,\}$\;
    \lIf{$R=\emptyset$}{\Await asset-ready $\lor$ input $\lor$ completion; \Continue}
    $j^*\leftarrow\arg\min_{j\in R}\begin{cases}\ell_j-\beta\,\delta_j & \pi=\textsc{sjf+aging}\\ t_{{in},j} & \pi=\textsc{fcfs}\end{cases}$\;
    $P^*\subseteq F,\ |P^*|=c(n_{j^*})$;\quad $F\leftarrow F\setminus P^*$;\quad $Q_{PQ}\leftarrow Q_{PQ}\setminus\{j^*\}$\;
    \texttt{pin}$(j^*,P^*)$\;
  }
}

\Proc{\textsc{OnComplete}$(j,P)$}{
  \texttt{send}$(j.{res})$;\quad \texttt{del}$(K_{0,j},K_{1,j})$\tcp*{single-use}
  $F\leftarrow F\cup P$\;
}
\end{algorithm}

\subsection{\label{subsec:algo}\emph{ProSwiftSNNI} Scheduling Procedures}
Algorithm~\ref{alg:proswift} specifies the corresponding seven procedures. Each procedure runs on one node and updates only that node's state.

On the Dealer, \textsc{Gen} generates a cryptographic asset only when sufficient Dealer memory is free. \textsc{Replenish} refills each model's reserve toward its target while the reserve fits within the storage budget. \textsc{Assign} handles each incoming requests. On a \emph{reserve-hit}, it claims a reserved cryptographic asset. On a \emph{reserve-miss}, it calls \textsc{Gen} to generate the cryptographic asset on demand. These on-demand $T_{pre}$ jobs take priority over replenishment. \textsc{Assign} then stages the cryptographic asset: it delivers $K_0$ to the Server's staging store and sends $K_1$ to the Client through size-classed SJF lanes. Once both keys are delivered, it releases the cryptographic asset's storage.

On the Server, \textsc{Admit} validates each advance notice, registers the job pair, and forwards the request to \textsc{Assign} on the Dealer. \textsc{OnInput} records the input arrival time and adds the $T_{on}$ job to $Q_{PQ}$. \textsc{Dispatch} starts a $T_{on}$ job when its cryptographic asset is staged, its input has arrived, and at least $c(n)$ cores are free. \textsc{OnComplete} returns the result, deletes the consumed cryptographic asset, and releases the cores.

\noindent\textbf{Policies.}
Under FCFS, the dispatcher selects the ready $T_{on}$ job whose input arrived earliest. Under SJF+aging, it selects the ready $T_{on}$ job with the lowest score:
\begin{equation}
s_j = \ell_j - \beta\,\delta_j,
\label{eq:sjf}
\end{equation}
where $\ell_j = e_{on}(n_j)$ is the profiled online execution time and $\delta_j = t - t_{in,j}$ is the time elapsed since the $T_{on}$ job's input arrival. Aging starts at input arrival. The advance notice thus does not increase a $T_{on}$ job's priority. The weight $\beta$ balances average turnaround time and starvation of long jobs. Setting $\beta = 0$ gives pure SJF, which minimizes average completion time on a single machine~\cite{smith1956various}. As $\beta$ increases, the scheduling order approaches FCFS. We use $\beta = 0.5$. A waiting job gains $0.5$\,s of priority for every second it waits.

Both policies consider only ready $T_{on}$ jobs with sufficient free cores. A $T_{on}$ job remains ineligible while its cryptographic asset is in transit. Therefore, it cannot block $T_{on}$ jobs whose cryptographic assets are already staged. Similarly, a $T_{on}$ job that requires more cores than are available cannot block smaller $T_{on}$ jobs that can run with the available cores.

Each dispatch decision scans $Q_{PQ}$ once and selects the required cores. Its complexity is therefore $O(\lvert Q_{PQ}\rvert + P_S)$. This overhead is small compared with the shortest $e_{on}$ time. For M1, this $e_{on}$ time is $1.18$\,s (Table~\ref{tab:model_specs}).

\section{\label{sec:methodology}Experimental Methodology}
\noindent\textbf{Testbed.} We run all experiments on AMD EPYC 9654 (Genoa) nodes of the Snellius supercomputer. The Dealer, Server, and Client run on separate nodes. Each node is allocated 24 cores and 64\,GiB of memory. Both \emph{ProSwiftSNNI} and \emph{MS-SHARK} use the identical hardware, equal compute resources, same network topology, SNNI protocol, and libraries. Thus, the two systems differ only in their serving layers and core placement. \emph{ProSwiftSNNI} pins $T_{on}$ jobs to cores using \texttt{taskset}. In contrast, \emph{MS-SHARK} leaves core placement to the operating system, following SHARK's native behaviour. Our testbed provides an $NVMe$ storage volume shared by the Dealer and the Server. Therefore, we use the shared-storage mode to write $K_0$. The Client key $K_1$ remains in a Dealer-only directory that is inaccessible to the Server. Only $K_1$ is transferred over the emulated network link. All components are implemented in C++.

\noindent\textbf{Network emulation.}
The Client's share $K_1$ is gigabyte-scale. Therefore, bandwidth determines its cross-node delivery time. We emulate four Client network tiers. LAN uses the native link, which provides $2.5$--$3.2$\,Gbit/s. We cap the cross-node delivery bandwidth at $500$\,Mbps for Wi-Fi, $250$\,Mbps for 5G, and $100$\,Mbps for WAN. Commercial 5G throughput varies widely across deployments~\cite{narayanan2020first}. Therefore, we model 5G as an intermediate tier. The sender paces each transfer based on the number of bytes sent. The measured rates reach $92$--$93\%$ of each cap. We keep the round-trip time fixed to isolate the effect of bandwidth. 

\noindent\textbf{Workloads.}
Following \emph{SwiftSNNI}~\cite{swiftsnni}, our model variants span more than two orders of magnitude in Client-key size, from $0.15$\,GiB (M1) to $33.8$\,GiB (VGG-16). We evaluate two workloads, \emph{Mixed} and \emph{Light-Dominant}. Table~\ref{tab:model_specs} specifies their composition. Requests arrive according to a Poisson process with rate $\lambda$~\cite{harcholbalter2003size, kwon2023efficient}. Each run in Table~\ref{tab:main} serves $|\mathcal{J}|=200$ requests with Poisson arrivals at $\lambda\in\{0.5, 1.0\}$\,req/s. The bandwidth sensitivity study serves $100$ requests at $\lambda=0.25$\,req/s. Each request sends its advance notice before its input ($t_{a,j} < t_{in,j}$). The Client submits its input immediately after receiving $K_1$. Thus, the lead time $L_j$ equals the time required to stage $K_1$, and the staging delay $d_j$ is zero.

\noindent\textbf{Baseline.} 
Our baseline is \emph{MS-SHARK}, a distributed deployment of SHARK~\cite{gupta2025shark} on the same nodes as \emph{ProSwiftSNNI}. \emph{MS-SHARK} processes requests sequentially in arrival order. For each request, it generates one cryptographic asset, parallelizes, and then runs the $T_{on}$ job on all available cores. It uses OpenMP~\cite{openmp} for multithreading and Eigen~\cite{eigen3} for modular-arithmetic matrix operations. 

To our knowledge, no existing serving system supports a Dealer and a Server on separate nodes. \emph{SwiftSNNI}~\cite{swiftsnni} assumes that they are co-located. Neither system batches across requests. Instead, each request runs one inference over its own batch of $B_j$ inputs. 

\noindent\textbf{Metrics.}
We report six metrics, as defined in Section~\ref{sec:ProblemFormulation}: the \emph{reserve-hit} rate $H$, throughput $X$, average turnaround time $\overline{\mathit{TAT}}$, average wait $\overline{W}$, makespan $C_{\max}$, and peak memory $\mu_{{peak}}$. We also report the speedups $S_X$ and $S_{\mathit{TAT}}$ over \emph{MS-SHARK} at the same workload and arrival rate.

\begin{table*}[ht!]

\caption{\textit{ProSwiftSNNI} vs.\ \textit{MS-SHARK}~\cite{gupta2025shark}. Each row represents one run of 200 requests. $X = 200/\text{makespan}$. Speedups are calculated against \textit{MS-SHARK} for the same workload and $\lambda$. Bold marks the best value for each metric and workload.}  
\label{tab:main}
\scriptsize 
\setlength{\tabcolsep}{3pt}
\renewcommand{\arraystretch}{1.0}
\begin{tabular}{cll c c c c c c c c c }
\toprule
\textbf{Workloads}
& \textbf{System} & \textbf{Policy} & \textbf{Arrival Rate}
& \textbf{Reserve-hit} & \textbf{Throughput} & \textbf{Throughput Speed up} & \textbf{Avg.\ TAT} & \textbf{Avg.\ TAT Speed up}
& \textbf{Avg.\ Wait\footnotemark[1]} & \textbf{MakeSpan} & \textbf{Peak Memory\footnotemark[2]} \\

& &  & $\bm{\lambda}$ {\scriptsize(req/s)} & $\bm{H}$\,(\%) & $\bm{X}$\,{\scriptsize(req/s)}
& $S_X$ ($\times$) & $\bm{\overline{TAT}}${\scriptsize(s)} &$S_{{TAT}}$ ($\times$) & $\bm{\overline{W}}^{\dagger}${\scriptsize(s)}
& {\scriptsize(s)} & $\bm{\mu_{peak}}$ {\scriptsize(GiB)} \\
\midrule
\multirow{4}{*}{\textbf{Mixed}}

& \multirow{2}{*}{*MS-SHARK\cite{gupta2025shark}}
  & \multirow{2}{*}{Sequential}  & 0.5 & N/A & 0.072 & - & 597.089 & - & 582.97 & 2779.2 & 46.16 \\
& &                       & 1.0 & N/A & 0.071 & - & 697.1 & - & 682.91 & 2829.3 & 50.74 \\

\cmidrule(lr){2-12}
& \multirow{4}{*}{ProSwiftSNNI}
  & \multirow{2}{*}{SJF+aging}  & 0.5 & \textbf{54} & 0.113 & 1.56 & 199.80 &2.99 & 184.93 & 1777.6 & 47.6 \\
& &                       & 1.0 & 45 & \textbf{0.186} & \textbf{2.63} & 175.20 &\textbf{3.98} & 166.40 & \textbf{1074.8} & 49.1 \\
\cmidrule(lr){3-12}
& & \multirow{2}{*}{FCFS} & 0.5 & 53 & 0.167 & 2.32 & \textbf{175.10} &3.41 & \textbf{165.20} & 1197 & \textbf{41.2} \\
& &                       & 1.0 & 46 & 0.130 &1.84 & 215.1 & 3.24& 204.94 & 1540.3 & 44.4 \\
\midrule
\multirow{4}{*}{\textbf{Light-}}
\multirow{4}{*}{\textbf{Dominant}}

& \multirow{2}{*}{*MS-SHARK\cite{gupta2025shark}}
  & \multirow{2}{*}{Sequential}  & 0.5 & N/A & 0.152 & - & 288.9 &- & 282.40 & 1313.9 & 43.68 \\
& &                       & 1.0 & N/A & 0.153 & - & 389.8 & - & 383.29 & 1305.2 & 54.82 \\

\cmidrule(lr){2-12}
& \multirow{4}{*}{ProSwiftSNNI}
  & \multirow{2}{*}{SJF+aging}  & 0.5 & 66 & 0.352 &2.32 & \textbf{27.50} &\textbf{10.51} & \textbf{18.04} & 567.9 & 41.9 \\
& &                       & 1.0 & 49 & 0.291 &1.90 & 81.70 &4.77 & 71.97 & 688 & 43.8 \\
\cmidrule(lr){3-12}
& & \multirow{2}{*}{FCFS} & 0.5 & \textbf{67} & 0.328 &2.16 & 31.30 &9.23 & 22.81 & 609.1 & \textbf{38.1} \\
& &                       & 1.0 & 51 & \textbf{0.404} & \textbf{2.64} & 75.30 &5.18 & 67.32 & \textbf{495.3} & 39.2 \\
\bottomrule
\end{tabular}
\end{table*}

\begin{figure*}[bp!]
  \centering
  \includegraphics[width=\textwidth]{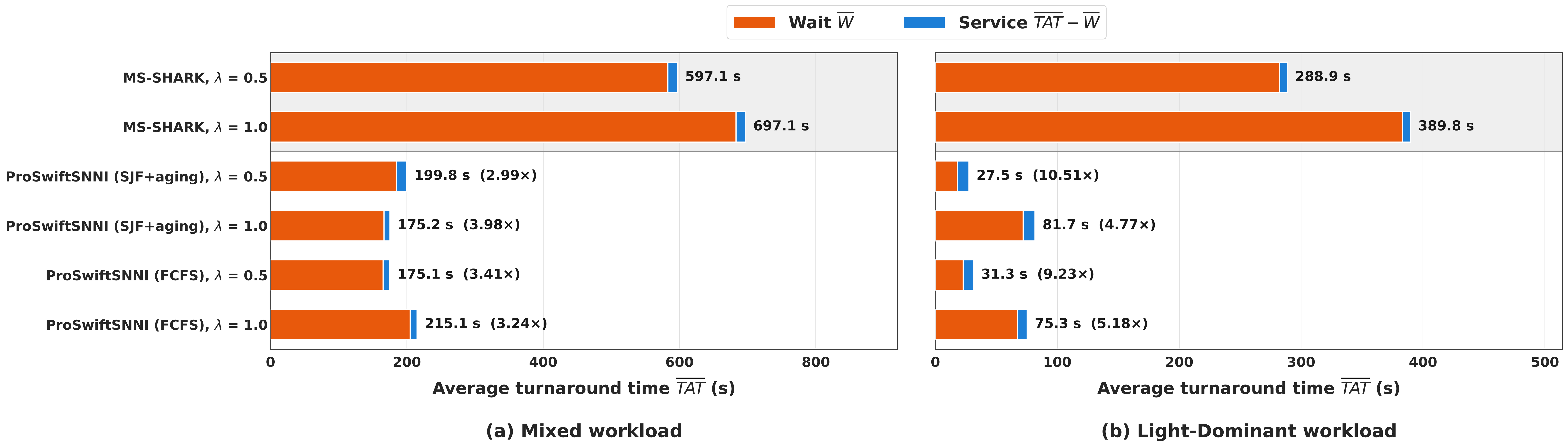} 
  \caption{Average turnaround time split into wait $\overline{W}$ and service time $\overline{\mathit{TAT}}-\overline{W}$ (Table~\ref{tab:main}; Section~\ref{sec:ProblemFormulation}). Labels report $\overline{\mathit{TAT}}$ and the speedup over \emph{MS-SHARK}.}
  \label{fig:tat_stages}
\end{figure*}

\section{\label{sec:evaluation}Evaluation}
We compare \emph{ProSwiftSNNI} with the \emph{MS-SHARK} baseline~\cite{gupta2025shark}. We address three evaluation questions (EQs). Each question examines a challenge identified in Section~\ref{sec:introduction}. Table~\ref{tab:main} compares both systems across two workloads, two arrival rates, and two scheduling policies. Each run serves 200 requests. 

\begin{itemize}
\item \textbf{EQ1 $\xrightarrow{\text{maps to}}$~\emph{C1: Reserve depletion}}: How much does on-demand $T_{pre}$ generation increase the baseline's average turnaround time? How much does the reserve reduce this overhead? How quickly does the reserve deplete under load?

\item \textbf{EQ2 $\xrightarrow{\text{maps to}}$~\emph{C2: Storage and memory limits}}: Does \emph{ProSwiftSNNI} stay within its memory limits? How do FCFS and SJF+aging affect average turnaround time, throughput, makespan, and peak memory usage?

\item \textbf{EQ3 $\xrightarrow{\text{maps to}}$~\emph{C3: Cross-node delivery cost}}: How does cross-node delivery cost change as Client bandwidth decreases from LAN to WAN? When does the Client link become the bottleneck?
\end{itemize}

\footnotetext[1]{$W = t_{start} - t_a$. In \textit{ProSwiftSNNI}, $t_{start}$ marks the start of the $T_{on}$ job. $W$ includes queueing, Client-induced delays, and cross-node staging. These delays include $T_{pre}$ generation after \emph{reserve-misses} and cross-node delivery of the Client key $K_1$, including TCP overheads. The service time, $\mathit{TAT}-W$, represents the $T_{on}$ job. In \textit{MS-SHARK}, requests are processed sequentially, and $t_{start}$ marks the start of $T_{pre}$ generation. $W$ captures queueing behind earlier requests. The service time, $\mathit{TAT}-W$, includes $T_{pre}$ generation and the $T_{on}$ job.}

\begin{figure*}[ht!] 
  \begin{center}
  \includegraphics[width=1\textwidth]{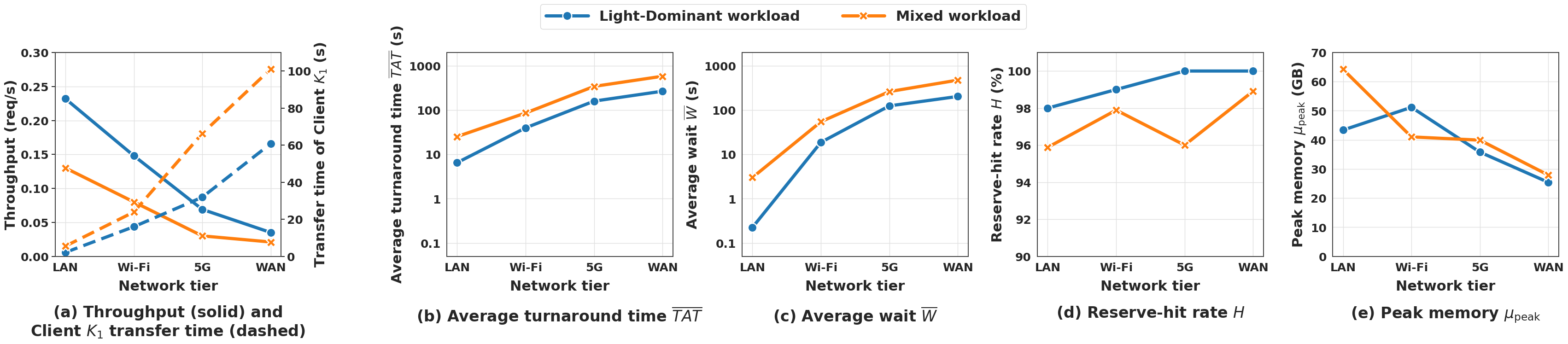}
  \caption{Sensitivity of ProSwiftSNNI to network bandwidth. We vary only the Client's network tier. Each run serves $100$ requests at $\lambda = 0.25$\,req/sec using SJF+aging. Peak memory ($\mu_{{peak}}$) is the sum of the Server's and Dealer's peak memory usage.}
  
  \label{fig:three_subfigsN}
  \end{center}
\end{figure*}

\noindent\textbf{EQ1: Reserve depletion.} \emph{MS-SHARK} serves requests sequentially and is already saturated at $\lambda=0.5$. Queueing behind earlier requests accounts for $98$--$99\%$ of its average turnaround time in all four configurations. $T_{pre}$ generation dominates the service time. It accounts for $81\%$ of the profiled service time for the Mixed workload (Table~\ref{tab:model_specs}). Doubling $\lambda$ changes \emph{MS-SHARK} throughput by less than $2\%$. Throughput decreases by $1.8\%$ on Mixed and increases by $0.7\%$ on Light-Dominant. Throughput therefore remains nearly flat. Requests queue longer at $\lambda=1.0$. Average turnaround time increases from $597.089$ to $697.1$\,s on Mixed and from $288.9$ to $389.8$\,s on Light-Dominant workloads.

\footnotetext[2]{$\mu_{{peak}}$ is the sum of the Server's and Dealer's peak memory usage. We compare this value with the combined memory of both nodes, $M_S + M_D$.}

\emph{ProSwiftSNNI} removes $T_{pre}$ generation from the critical serving path for \emph{reserve-hits}. It reduces average turnaround time by $3.24$-$10.5\times$ across the eight matched configurations. The geometric mean reduction is $4.9\times$. The largest reduction occurs on Light-Dominant at $\lambda=0.5$ with SJF+aging. Average turnaround time falls from $288.9$ to $27.5$\,s. Throughput increases in every configuration. The increase ranges from $1.56$ to $2.6\times$, with a geometric mean of $2.1\times$. Since $X=|\mathcal{J}|/C_{\max}$, makespan decreases by the same factor. The largest throughput gain occurs on Light-Dominant at $\lambda=1.0$ with FCFS. Throughput increases from $0.153$ to $0.404$\,req/s.

The reserve depletes under sustained load. At $\lambda=1.0$, the \emph{reserve-hit} rate falls from $66$--$67\%$ to $49$--$51\%$ on Light-Dominant. It falls from $53$--$54\%$ to $45$--$46\%$ on Mixed. About half of all requests then miss the reserve. The single Dealer cannot replenish cryptographic assets as quickly as requests consume them. Mixed has a lower \emph{reserve-hit} rate because its large-model cryptographic assets take longer to generate and stage.

For \emph{ProSwiftSNNI}, waiting accounts for $93$--$95\%$ of the average turnaround time on Mixed and $66$--$89\%$ on Light-Dominant workloads (Figure~\ref{fig:tat_stages}). \emph{Reserve-misses} put $T_{pre}$ generation back on the critical serving path. In the Mixed run with SJF+aging at $\lambda=0.5$, \emph{reserve-misses} have an average turnaround time of $374.3$\,s. \emph{Reserve-hits} have an average of $48.2$\,s. Light-Dominant cryptographic assets are smaller, so their generation is shorter. Therefore, the service time takes a larger share of average turnaround time. For \emph{ProSwiftSNNI}, the service time, $\overline{\mathit{TAT}}-\overline{W}$, ranges from $8.0$--$14.9$\,s. This exceeds the profiled execution time $e_{{on}}$ (Table~\ref{tab:model_specs}). We attribute the difference to contention among concurrent jobs. 

\noindent\textbf{EQ2: Storage and memory limits.} \emph{ProSwiftSNNI} uses less peak memory than \emph{MS-SHARK} in seven of the eight matched configurations. Its $\mu_{{peak}}$ ranges from $38.1$ to $49.1$\,GiB. The corresponding range for \emph{MS-SHARK} is $43.68$ to $54.82$\,GiB. Both systems remain within the combined memory capacity of $M_S+M_D=128$\,GiB.

The largest reduction is $28.5\%$. It occurs on Light-Dominant at $\lambda=1.0$ with FCFS. The only increase is $3.1\%$. It occurs on Mixed at $\lambda=0.5$ with SJF+aging. FCFS uses $9.1$--$13.4\%$ less peak memory than SJF+aging across all matched configurations. This makes FCFS better suited to deployments with tight memory limits.

A lower \emph{reserve-hit} rate does not always reduce throughput. When $\lambda$ increases from $0.5$ to $1.0$, throughput increases for Mixed with SJF+aging, from $0.113$ to $0.186$\,req/s. It also increases for Light-Dominant with FCFS, from $0.328$ to $0.404$\,req/s. However, throughput decreases for Light-Dominant with SJF+aging, from $0.352$ to $0.291$\,req/s. It also decreases for Mixed with FCFS, from $0.167$ to $0.130$\,req/s. For Mixed with FCFS configuration, makespan also increases by $29\%$. We attribute the throughput decrease to a \emph{convoy effect}~\cite{blasgen1979convoy}. As the reserve depletes, FCFS starts long, large-model jobs in arrival order and place these $T_{on}$ jobs at the head of the \emph{Priority Queue}. These $T_{on}$ jobs occupy their cores for longer periods and delay the shorter $T_{on}$ jobs that follow them.

The better scheduling policy depends on the workload and arrival rate. At $\lambda=0.5$, FCFS performs better on Mixed. It achieves $1.49\times$ higher throughput, $12.4\%$ lower $\overline{\mathit{TAT}}$, and $32.7\%$ shorter makespan than SJF+aging. On Light-Dominant, SJF+aging performs better. It achieves $1.07\times$ higher throughput and $12.1\%$ lower $\overline{\mathit{TAT}}$ than FCFS.

At $\lambda=1.0$, the policy rankings reverse for both workloads. On Mixed, SJF+aging achieves $1.43\times$ higher throughput, $18.6\%$ lower $\overline{\mathit{TAT}}$, and $30.2\%$ shorter makespan than FCFS. On Light-Dominant, FCFS achieves $1.39\times$ higher throughput, $7.8\%$ lower $\overline{\mathit{TAT}}$, and $28.0\%$ shorter makespan than SJF+aging.

On Mixed, the reversal reflects increased reserve pressure. With a warm reserve, FCFS preserves arrival order. As the reserve depletes, more requests require on-demand $T_{pre}$ generation. SJF+aging then allows shorter jobs to run ahead of longer jobs.

\noindent\textbf{EQ3: Cross-node delivery cost.} Figure~\ref{fig:three_subfigsN} shows the bandwidth sensitivity study across four Client network tiers: LAN, Wi-Fi, 5G, and WAN. We keep the reserve warm at $\lambda=0.25$\,req/s and use 100 requests. This setup isolates the effect of network bandwidth. 

The transfer time of $K_1$ increases sharply as bandwidth decreases (Figure~\ref{fig:three_subfigsN}(a)). From LAN to WAN, transfer time increases from $2.1$ to $60.8$\,s on Light-Dominant ($29\times$). It increases from $5.5$ to $101$\,s on Mixed ($18\times$). Throughput falls by $6$--$7\times$. It reaches $0.035$\,req/s on Light-Dominant and $0.021$\,req/s on Mixed.  

On WAN, average turnaround time reaches $267$\,s on Light-Dominant and $582$\,s on Mixed (Figure~\ref{fig:three_subfigsN}(b)). Across the four network tiers, transfer time accounts for $17$--$40\%$ of average turnaround time.

Waiting time increases even more sharply than transfer time (Figure~\ref{fig:three_subfigsN}(c)). Its share of average turnaround time rises from $3$--$12\%$ on LAN to $76$--$82\%$ on 5G and WAN. Requests spend this time waiting for available network bandwidth capacity in the \emph{Distribution Queue}. On Wi-Fi, 5G, and WAN, the product of throughput and average transfer time ranges from $1.9$ to $2.4$. By Little's law~\cite{little1961proof}, this corresponds to about two concurrent transfers. The Client link therefore limits throughput.

The \emph{reserve-hit} rate remains between $96$ and $100\%$ across all four tiers (Figure~\ref{fig:three_subfigsN}(d)). $T_{pre}$ generation therefore remains off the critical serving path. The observed performance changes in (a)--(c)  reflect cross-node delivery costs.

Peak memory decreases from LAN to WAN (Figure~\ref{fig:three_subfigsN}(e)). It falls from $43$--$64$\,GiB to $25$--$28$\,GiB. Slower links reduce throughput and limit the number of $T_{on}$ jobs executing concurrently. By Little's law, on average, about $1$--$2$ jobs execute such $T_{on}$ jobs concurrently on LAN. On WAN, the average falls to $0.1$ $T_{on}$ jobs. Cross-node delivery therefore increases average turnaround time without increasing peak memory usage. A warm reserve hides $T_{pre}$ generation time but cannot hide cross-node delivery time.

\noindent\textbf{Limitations.}
We run each setting once. Repeated runs will quantify run-to-run variation. \emph{ProSwiftSNNI} emulation varies bandwidth, which
governs the cross-node delivery time of gigabyte-scale key shares. We keep
round-trip time fixed during the interactive \emph{online inference} phase. The evaluation measures the combined effect of concurrency, the cryptographic asset reserve, advance
notice, and the scheduling policy. 

\section{\label{sec:relatedwork}Related Work}
\noindent\textbf{Secure inference protocols.}
SNNI builds on two-party computation with offline preprocessing ($T_{pre})$~\cite{mohassel2017secureml} and on FSS~\cite{boyle2015function, boyle2019secure}. Recent surveys review secure inference for convolutional neural network (CNNs)~\cite{ng2023sok, mann2023towards} and transformers~\cite{kei2026sok}. CrypTFlow2~\cite{rathee2020cryptflow2} and Cheetah~\cite{huang2022cheetah} reduce the cryptographic cost per request. Delphi~\cite{mishra2020delphi} moves homomorphic encryption~\cite{fan2012somewhat} for linear layers to $T_{pre}$ to reduce $T_{on}$ job latency. However, the Client and the Server must perform the $T_{pre}$ together. Therefore, $T_{pre}$ cannot begin before the Client is known. In the trusted-dealer setting targeted by \emph{ProSwiftSNNI}, the Dealer can generate cryptographic assets before any request arrives.

In FSS-based SNNI, a trusted Dealer generates correlated randomness offline. This reduces online computation~\cite{boyle2019secure}. Later work reduces FSS key sizes~\cite{boyle2021function}, adds new primitives and GPU support~\cite{ryffel2020ariann, gupta2022llama, jawalkar2024orca}, extends FSS to transformers~\cite{gupta2023sigma}, and provides active security~\cite{gupta2025shark}. Grotto~\cite{storrier2023grotto}, FuseFSS~\cite{fusefss2026}, and LightSHARK~\cite{zeng2026lightshark} further reduce FSS key sizes or combine keys. However, cryptographic assets remain large. SIGMA generates $18.1\,GiB$ of FSS keys for a single BERT-base inference at sequence length $128$~\cite{fusefss2026}. These works focus on reducing the cryptographic cost of individual requests. In contrast, \emph{ProSwiftSNNI} schedules multiple concurrent requests on top of these SNNI protocols.

\noindent\textbf{Preprocessing at serving scale.}
Garimella et al.~\cite{garimella2021cryptonite, GarimellaPI} show that storing $T_{pre}$ results for each inference is costly at realistic arrival rates. As a result, $T_{pre}$ may shift to the $T_{on}$ path. Their work optimizes two-party SNNI protocols without a separate Dealer. Matchmaker~\cite{jawalkar2025matchmaker} shows that fetching FSS keys from storage can significantly increase $T_{on}$ latency. A system-level study also reports the $T_{pre}$ cost of FSS-based inference alongside its latency~\cite{huang2026beyondlatency}. \emph{SwiftSNNI}~\cite{swiftsnni} overlaps $T_{pre}$ jobs for future requests with active $T_{on}$ jobs on one Server. \emph{ProSwiftSNNI} moves $T_{pre}$ to a separate Dealer. It also accounts for cross-node delivery and storage in the schedule. Other systems avoid FSS key distribution through trusted hardware. An FSS accelerator in trusted mode generates keys locally~\cite{huang2026trusted}. A Trusted Execution Environment (TEE) eliminates communication during correlated-OT generation~\cite{li2026silentflow}. \emph{ProSwiftSNNI} requires no trusted hardware and relies only on the SNNI's trusted Dealer.

\noindent\textbf{Scheduling models and ML serving.} The Resource-Constrained Multi-Project Scheduling Problem (RCMPSP) models projects with precedence-constrained activities that share resources~\cite{sanchez2023resource, blazewicz1983scheduling}. Cryptographic assets do not fit either of its two basic resource classes. Unlike renewable resources, each cryptographic asset is consumed only once. Unlike non-renewable resources with an exogenous supply~\cite{carlier1982scheduling}, cryptographic assets are generated by scheduled $T_{pre}$ jobs. Cumulative resources~\cite{neumann2003project} capture this production and consumption. However, existing models do not capture \emph{cross-node staging}. Exact methods are too slow for online serving~\cite{mann2011optimization}. List scheduling with priority rules~\cite{lawrence1993resource} provides a practical alternative. \emph{ProSwiftSNNI} adopts this approach (Section~\ref{subsec:algo}). Model-serving systems~\cite{crankshaw2017clipper, shen2019nexus} schedule requests as independent jobs. They do not model the $T_{pre}\to T_{on}$ dependency. Memory-efficient serving systems share reusable model state across instances~\cite{li2022tetris}. Single-use cryptographic assets do not allow this reuse.

 \section{\label{sec:conclusion}Conclusion}

This work presented \emph{ProSwiftSNNI}, the first \emph{memory-aware scheduler} for distributed SNNI serving in the trusted-dealer setting. It serves requests from a reserve of pre-generated cryptographic assets. It schedules cryptographic asset generation and cross-node delivery within storage limits. It does so without modifying the underlying SNNI protocol. Compared with the \emph{MS-SHARK} baseline, \emph{ProSwiftSNNI} reduces average turnaround time by up to $10.5\times$ ($4.9\times$ geometric mean) and increases throughput by up to $2.6\times$ ($2.1\times$ geometric mean). It also reduces peak memory usage by up to $28.5\%$.

Once the reserve hides generation, the Client link becomes the throughput bottleneck on Wi-Fi, 5G, and WAN. The transfer time of the Client key increases by up to $29\times$ from LAN to WAN. Advance notice hides this cross-node delivery cost only when the lead time is long enough to cover it.

Future work will investigate multiple cooperating Dealers, since a single Dealer cannot refill the reserve under sustained load. It will also explore workload-aware reserve targets and support for additional SNNI protocols.

\section{Acknowledgment}
This work has received funding from the European Union’s Horizon Europe research and innovation programme under the LICORICE project (Grant Agreement No.~101168311).


\bibliographystyle{ACM-Reference-Format}
\bibliography{Bibliography}
\end{document}